\documentclass[11pt]{article}
\usepackage[utf8]{inputenc}
\usepackage[T1]{fontenc}
\usepackage{mathptmx}
\usepackage[letterpaper,margin=1in]{geometry}
\usepackage{microtype}
\usepackage{graphicx}
\usepackage{booktabs}
\usepackage{array}
\usepackage{amsmath}
\usepackage{algorithm}
\usepackage{enumitem}
\usepackage{xcolor}
\usepackage[font=small,labelfont=bf]{caption}
\usepackage[authoryear,round]{natbib}
\usepackage{url}
\usepackage[colorlinks=true,linkcolor=black,citecolor=blue!50!black,urlcolor=blue!50!black]{hyperref}
\usepackage{textcomp}

\DeclareUnicodeCharacter{226B}{\ensuremath{\gg}}
\DeclareUnicodeCharacter{2212}{\ensuremath{-}}
\DeclareUnicodeCharacter{2016}{\ensuremath{\|}}
\DeclareUnicodeCharacter{00B7}{\ensuremath{\cdot}}
\DeclareUnicodeCharacter{00D7}{\ensuremath{\times}}
\DeclareUnicodeCharacter{00B5}{\textmu}
\DeclareUnicodeCharacter{00B2}{\textsuperscript{2}}
\DeclareUnicodeCharacter{1D4F}{\textsuperscript{k}}
\DeclareUnicodeCharacter{2074}{\textsuperscript{4}}
\DeclareUnicodeCharacter{2075}{\textsuperscript{5}}
\DeclareUnicodeCharacter{2076}{\textsuperscript{6}}
\DeclareUnicodeCharacter{2082}{\textsubscript{2}}
\DeclareUnicodeCharacter{221A}{\ensuremath{\surd}}

\title{\textbf{When Does a K-d Tree Stop Paying Off? An Empirical Study of Exact Nearest Neighbor Search Across Dimensions}}
\author{Md Shahnawaj Alom Limon\\[2pt]
\small\emph{Independent Researcher, Bloomington, Illinois, USA}\\
\small\texttt{mlimon3@ilstu.edu}}
\date{}

\begin{document}
\maketitle
\begin{abstract}
A common rule of thumb says a k-d tree only beats a linear scan when the number of points n is much larger than 2\textsuperscript{k}, where k is the number of dimensions. I tested that rule with a bucket k-d tree written in C, compared against scikit-learn's KDTree and BallTree and a BLAS-based brute-force scan, on synthetic data with up to one million points and on two real datasets. Every experiment ran on two machines: an Apple M1 laptop and an AMD EPYC cloud server provided by GitHub Actions. For exact 1-nearest-neighbor search on uniform data, the tree stopped paying off at about 9 to 10, 12 and 13 dimensions for 10,000, 100,000 and 1,000,000 points. That is 3.6 to 6.9 dimensions earlier than k = log\textsubscript{2} n, and a hundredfold increase in data moved the break-even point by fewer than four dimensions. The two machines broke even within one dimension of each other even though brute force ran 1.5 to 3.0 times faster on the M1. What mattered was the cost of one tree distance measured in brute-force distances, which was similar on both machines (5.4 and 6.3), so the tree had to skip roughly 80 to 85\% of the points just to break even. Low-dimensional real data still favored the tree strongly: on 2-D housing coordinates it answered queries about 130 times faster than brute force on both machines. On Fashion-MNIST the tree was 20 to 63 times slower than brute force on raw pixels. After reducing the images to 16 principal components it ran 26 to 60 times faster than a raw scan, at a cost of 4 points of 1-NN accuracy (80.4\% against 84.4\%). Choosing split axes by widest spread instead of cycling cut query time 25- to 28-fold on stretched 16-D data. Code, raw results from both machines and the workflow that produced the second machine's results are released with the paper.

\end{abstract}

\section{Introduction}

A lot of software comes down to nearest neighbor search. A map finding the closest charging station, a recommender pulling similar products, a k-nearest-neighbors classifier labeling a new example: each needs the point in a dataset that sits closest to a query. When points have only a handful of coordinates, the textbook answer is the k-d tree \citep{bentley1975}. It splits space one coordinate at a time and, for well-behaved data, finds a nearest neighbor in logarithmic expected time \citep{friedman1977}.

The catch is dimensionality. As the number of coordinates k grows, the tree's pruning test stops ruling anything out, and a search ends up checking nearly every point. \citet{weber1998} showed that partitioning methods like this are beaten on average by a plain sequential scan once k passes about ten. Practitioners tend to carry a shorter version around: a k-d tree is worth it only when n ≫ 2\textsuperscript{k}. The rule is easy to remember, but it does not say where the line actually falls on current hardware, where a brute-force scan runs as one large matrix multiplication and does each distance much more cheaply than a tree walk.

This paper measures where that line falls. Its contributions are:

\begin{itemize}[leftmargin=1.5em,itemsep=2pt]
\item A small k-d tree in C (about 120 lines), tested against brute force, that counts every distance it computes. The count separates how much work a search does from how fast the machine does it.
\item A sweep from 2 to 64 dimensions on uniform and clustered data, comparing the tree with scikit-learn's KDTree and BallTree and with a BLAS brute-force scan, repeated on an Apple M1 laptop and an AMD EPYC cloud server run through GitHub Actions.
\item Break-even measurements at 10\textsuperscript{4}, 10\textsuperscript{5} and 10\textsuperscript{6} points that test the n ≫ 2\textsuperscript{k} rule directly, plus results on two real datasets, including what it costs in accuracy to shrink Fashion-MNIST with PCA until the tree becomes useful.
\item Two smaller ablations, on the split-axis rule and on bucket size.
\end{itemize}

Section 2 reviews the k-d tree and related structures. Section 3 describes the implementation and Section 4 the experimental setup. Section 5 reports results, including a comparison of the two machines, Section 6 turns them into practical guidance, Section 7 lists the main threats to validity and Section 8 concludes.

\section{Background}

\subsection{The k-d tree}

A k-d tree is a binary search tree over k-dimensional points in which each level compares a different coordinate \citep{bentley1975}. In the classic version, the node at depth d splits on coordinate d mod k: in two dimensions the root splits on x, its children on y, their children on x again. Points with a smaller value on the node's coordinate go left and the rest go right. Geometrically, every node draws an axis-aligned line (a hyperplane in higher dimensions) through its point, and each subtree owns one side of it. Figure 1 shows a tree built from seven points. A is the median on x and cuts the square with a vertical line. B and C are the medians on y within their halves, and D, E, F and G split on x again.

\begin{figure}[htbp]
\centering
\includegraphics[width=0.98\linewidth]{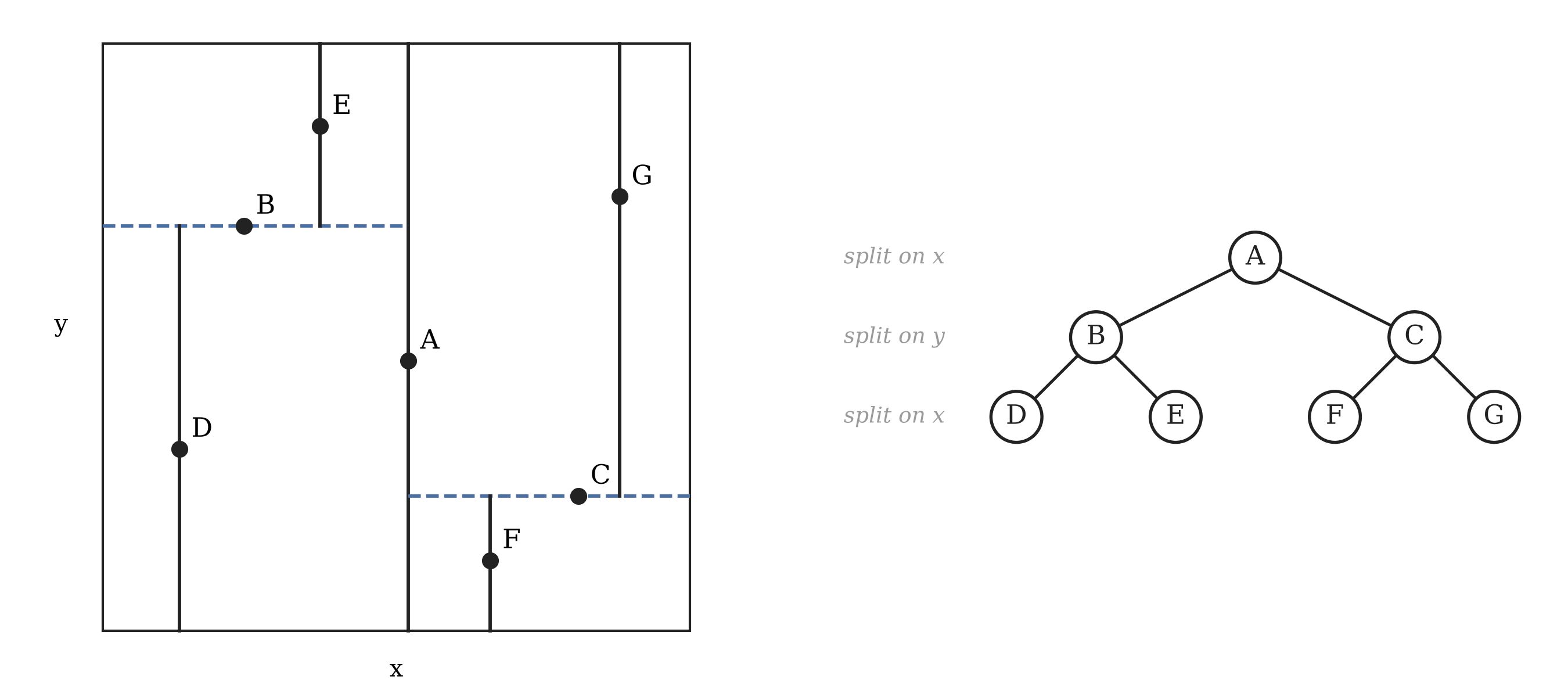}
\caption{A k-d tree over seven points. Left: the plane after each split (solid lines split on x, dashed lines on y). Right: the tree those splits produce.}
\end{figure}

Building the tree from all points at once, with the median at every level, keeps it balanced with height near log\textsubscript{2} n. Inserting points one at a time in an unlucky order, for example sorted by x, can turn the tree into something close to a linked list. Rotations, which keep AVL and red-black trees balanced, do not carry over cleanly, because rotating a node changes which coordinate each level splits on. Rebuilding the affected part of the tree is the usual fix \citep{larocca2021}. Deletion is awkward for a related reason. Removing an internal node needs a replacement point with the smallest value on that node's coordinate, and because lower levels split on other coordinates, that point can sit in either branch.

\subsection{Nearest neighbor search and its cost}

Nearest neighbor search walks down to the region that would contain the query q, keeps the closest point seen so far, and then backs up. At each node it asks one question: is the splitting line closer to q than the best distance found so far? If not, nothing on the far side can be closer, and the whole subtree is skipped. Figure 2 traces this on the tree from Figure 1. The search visits A, then C, and finds C at distance 1.21. It checks G, which lies on the query's side of C's horizontal line, and F, because the circle of radius 1.21 crosses that line. It does not reach A's vertical line, 2.4 units away, so B, D and E are skipped without computing a single distance to them.

\begin{figure}[htbp]
\centering
\includegraphics[width=0.98\linewidth]{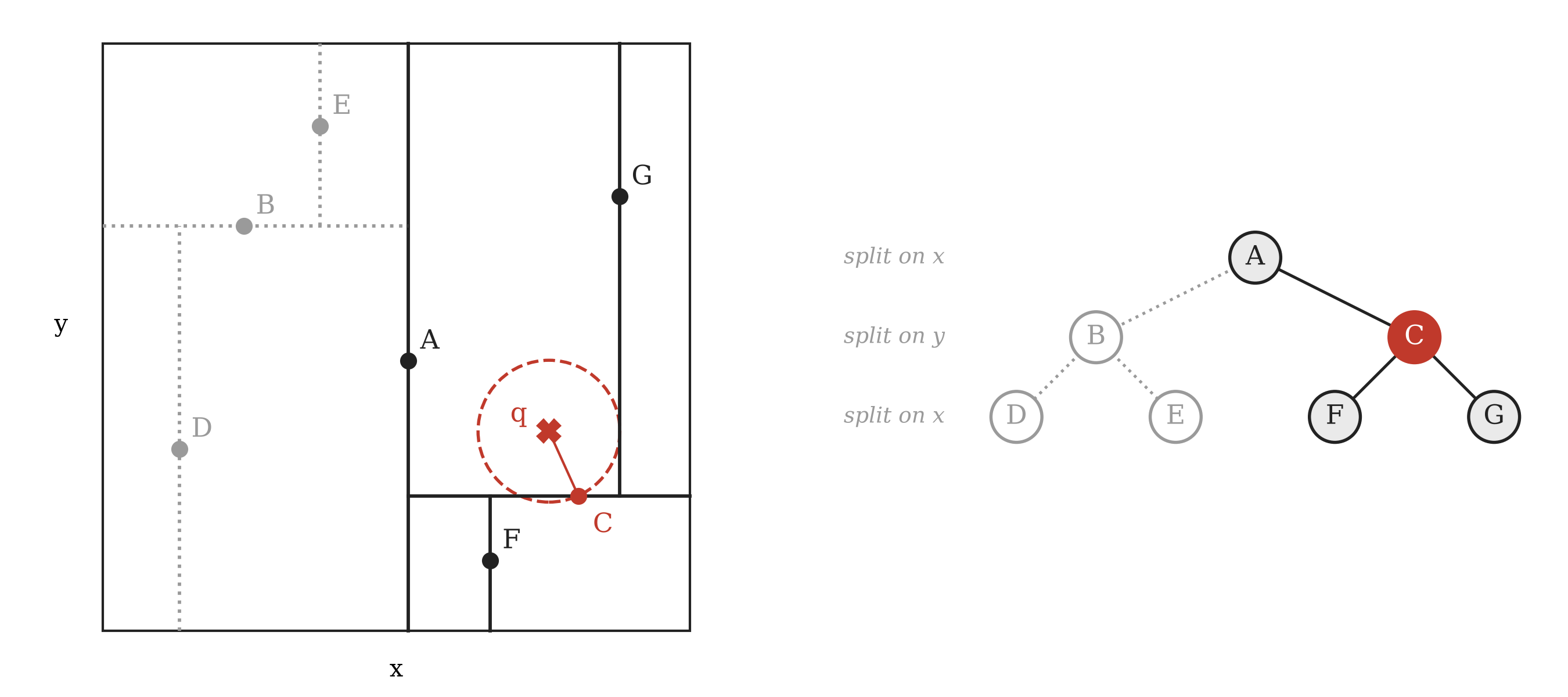}
\caption{Nearest neighbor search for query q. The dashed circle has the radius of the best distance found (to C). Grey dotted parts of the plane and tree were pruned; filled nodes were visited.}
\end{figure}

Table 1 summarizes the standard costs. Construction with linear-time median selection takes O(n log n). Exact search and insertion follow one root-to-leaf path. Range search is slower than it looks: \citet{lee1977} showed that a region query takes O(n\textsuperscript{1−1/k}) time in the worst case, plus the time to report the m points found, so the bound drifts toward n as k grows. Nearest neighbor search takes O(log n) expected time for well-behaved data in low dimensions \citep{friedman1977}. That word "low" is the subject of this paper.

\begin{table}[htbp]
\centering
\small
\caption{Cost of k-d tree operations for n points in k dimensions (m = number of points reported).}
\begin{tabular}{>{\raggedright\arraybackslash}p{\dimexpr 0.3187\linewidth-2\tabcolsep\relax}>{\raggedright\arraybackslash}p{\dimexpr 0.4176\linewidth-2\tabcolsep\relax}>{\raggedright\arraybackslash}p{\dimexpr 0.2637\linewidth-2\tabcolsep\relax}}
\toprule
\textbf{Operation} & \textbf{Balanced tree} & \textbf{Degenerate tree} \\
\midrule
Construction & O(n log n) & – \\
Exact search & O(log n) & O(n) \\
Insertion & O(log n) & O(n) \\
Deletion & O(log n) average & O(n) \\
Range search & O(n\textsuperscript{1−1/k} + m) worst case & O(n) \\
Nearest neighbor & O(log n) expected, small k & O(n) \\
Space & O(n) & O(n) \\
\bottomrule
\end{tabular}
\end{table}

\subsection{The dimensionality problem}

Pruning only works when the distance to a splitting plane is usually larger than the best distance found so far. In high dimensions, distances between random points become similar to one another, and almost every plane ends up within reach of the query. Both sides must then be searched. \citet{weber1998} showed formally that partitioning and clustering methods degrade to linear cost at high dimensionality and that a simple sequential scan beats them on average beyond roughly ten dimensions. The informal rule n ≫ 2\textsuperscript{k} expresses the same idea in a form that depends on n: a balanced tree over n points is only about log\textsubscript{2} n levels deep, so once k exceeds that, some coordinates are never split along a search path at all.

\subsection{Related structures}

Quadtrees, which split a 2-D region into four quadrants at every node, came a year before the k-d tree \citep{finkel1974}. R-trees group nearby objects into nested bounding rectangles and were designed for disk-based spatial databases, so they can index regions as well as points \citep{guttman1984}. Ball trees replace axis-aligned cuts with nested hyperspheres, which can fit clustered data more tightly \citep{omohundro1989}. For very high dimensions, locality-sensitive hashing gives up on the exact nearest neighbor and returns one that is close enough with high probability \citep{indyk1998}. Variants of the k-d tree remain standard in ray tracing \citep{wald2006}, have been built entirely on GPUs \citep{zhou2008}, and ship in scikit-learn alongside the ball tree \citep{pedregosa2011}. This paper focuses on exact search, where the k-d tree and the brute-force scan are the two baselines people actually choose between.

\section{Implementation}

The tree is written in C, compiled with gcc -O3 -march=native, and called from Python through ctypes. It follows the bucket design of \citet{friedman1977}: internal nodes store only a split axis and value, and points live in leaves holding at most b points. After the build, points are copied into one contiguous array in leaf order, so each leaf's points sit next to each other in memory. Algorithm 1 shows the build and the query.

\begin{algorithm}[htbp]
\caption{Building the tree and answering an exact 1-nearest-neighbor query (b = bucket size).}
\small
\begin{verbatim}
Build(points, depth)
  if |points| <= b: return Leaf(points)
  axis <- depth mod k                       (cyclic rule)
        or the coordinate with widest range  (spread rule)
  s <- median of points along axis           (quickselect, linear time)
  return Node(axis, s, Build(points before s, depth + 1),
                       Build(points from s on, depth + 1))

Search(node, q, best)
  if node is a leaf:
      for each p in node:                    (count one distance per p)
          if dist2(p, q) < best.d2: best <- (p, dist2(p, q))
      return best
  diff <- q[node.axis] - node.split
  near, far <- (left, right) if diff < 0 else (right, left)
  best <- Search(near, q, best)
  if diff * diff < best.d2:                  (far side might hold a closer point)
      best <- Search(far, q, best)
  return best
\end{verbatim}
\end{algorithm}

Two split rules are supported: the classic cyclic rule, and the widest-spread rule of \citet{friedman1977}, which picks the coordinate whose values cover the largest range at that node. The query keeps squared distances, descends into the nearer child first, and visits the far child only when the squared gap to the splitting plane is smaller than the best squared distance. Each query records how many distances it computed and how many nodes it visited. Queries are passed in as one batch and looped over in C, so Python overhead is paid once per batch, the same as with scikit-learn.

Correctness was checked against brute force on 168 configurations: k from 1 to 32, n from 1 to 3,000, three bucket sizes, both split rules, and data with deliberate duplicate points and repeated coordinate values. Every answer matched. Every benchmark run in Section 5 also checks each method's distances against brute force before its timing is recorded.

\section{Experimental Setup}

\textbf{Machines and software.} The main results come from an Apple M1 laptop. Every experiment was repeated on a second machine: a GitHub Actions runner (ubuntu-latest) with an AMD EPYC 9V74 processor, 4 vCPUs and 16 GB of memory, launched from this paper's repository. Both machines used Python 3.13, NumPy 2.5.5 and scikit-learn 1.10.0. NumPy used OpenBLAS 0.3.34 on the EPYC machine and Apple Accelerate on the M1, so the two setups differ in CPU, BLAS library and compiler but not in library versions. On both machines everything ran single-threaded, with the BLAS library pinned to one thread (OPENBLAS\_NUM\_THREADS on the EPYC machine, VECLIB\_MAXIMUM\_THREADS on the M1), so the comparison is per core. Section 5.5 compares the two.

\textbf{Methods.} (1) The C tree with bucket size b = 16, fixed from a preliminary bucket-size sweep before the main runs (Section 5.4), and the cyclic rule unless stated otherwise. (2) scikit-learn KDTree and (3) BallTree, both with their default leaf\_size of 40. (4) Brute force written the way a NumPy user would write it: squared distances from the expansion ‖x‖² − 2q·x for 128 queries at a time, one matrix multiplication per chunk, then an argmin. All four return exact nearest neighbors.

\textbf{Data.} Synthetic sets used n = 100,000 points unless stated otherwise. \emph{Uniform} points were drawn from the unit cube. \emph{Clustered} points came from 20 Gaussian clusters with uniformly placed centers and standard deviation 0.05. \emph{Anisotropic} points were uniform, but coordinate j was scaled to the range [0, 2\textsuperscript{−j}], so the data is stretched along a few axes. For real data I used California Housing \citep{pace1997}, 19,433 districts after dropping rows with missing values, once as 2-D longitude and latitude and once as eight standardized numeric features. I also used Fashion-MNIST \citep{xiao2017}, with the 60,000 training images as the dataset and 1,000 test images as queries, both as raw 784-pixel vectors and after PCA fitted on the training images. All random data uses fixed seeds, so both machines searched exactly the same points.

\textbf{Measurements.} Each experiment used 1,000 queries (300 at n = 10\textsuperscript{6}) drawn from the same distribution as the data, or held out from it for California Housing. Times are the best of three runs over the whole query batch, reported per query; tree build time is reported separately. For the C tree I also report the share of points examined, which is the average number of distances computed per query divided by n. That share depends only on the data and the tree, never on the machine. The tolerance for the correctness check was 10\textsuperscript{−7}, the precision limit of the fast brute-force formula. To break exact ties between districts at identical coordinates, I added noise of order 10\textsuperscript{−9} to the standardized housing features.

\section{Results}

Sections 5.1 to 5.4 report the M1 run. Section 5.5 compares it with the EPYC run.

\subsection{Query time as dimensions grow}

Figure 3 and Table 2 show the main sweep. Brute force barely moves with k, staying between 115 and 152 µs per query, because its cost is dominated by touching all n points. The tree starts hundreds of times faster. On uniform data it is 490 times faster than brute force at k = 2, 15 times faster at k = 8 and 4.4 times faster at k = 10. Then it falls off a cliff. At k = 12 each query examines 29.5\% of the points and the two methods are roughly even, with brute force 3\% faster. At k = 16 the tree examines 97\% of the points and is 4 times slower, and at k = 64 it is 24 times slower, because it does the same work as a scan but one scalar distance at a time.

\begin{figure}[htbp]
\centering
\includegraphics[width=1.00\linewidth]{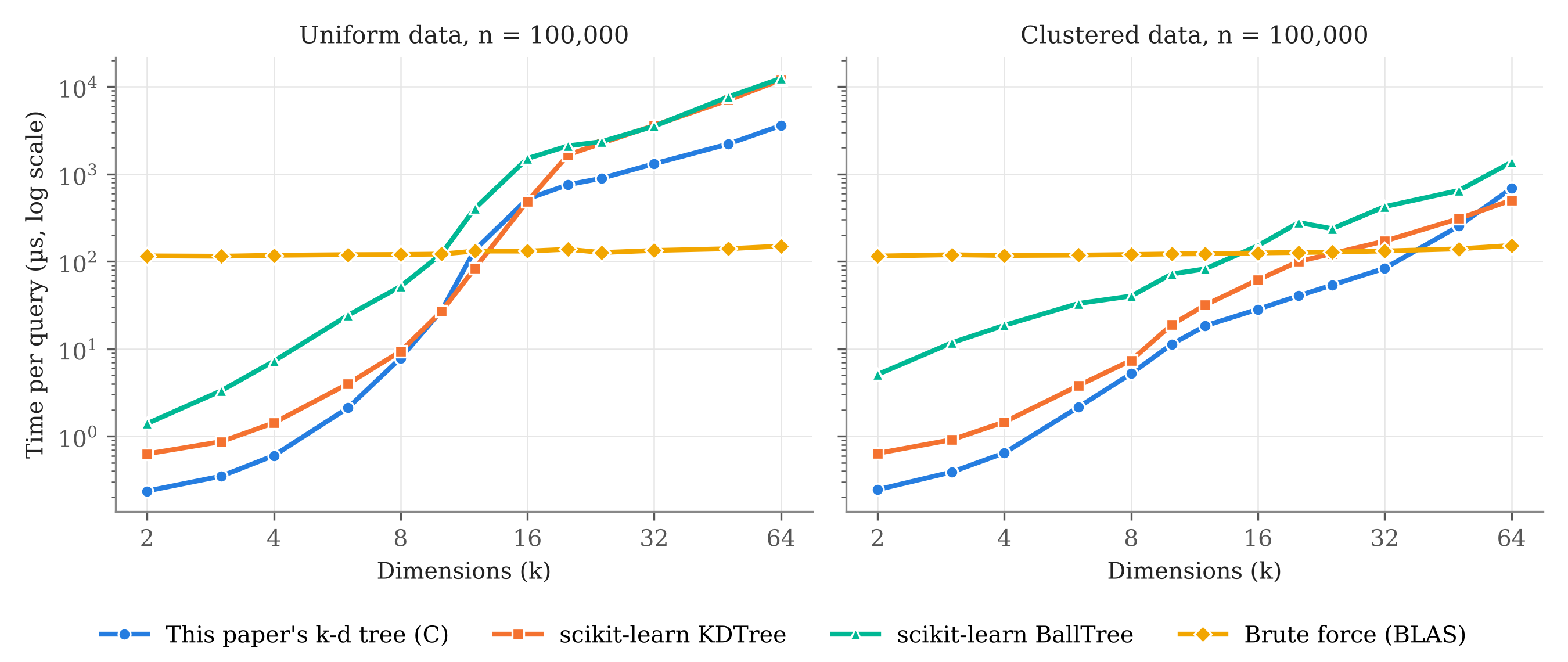}
\caption{Time per exact 1-NN query against dimension, n = 100,000, single thread, Apple M1. Brute force is nearly flat; every tree method crosses it.}
\end{figure}

\begin{table}[htbp]
\centering
\footnotesize
\caption{Time per query (µs) and the share of points the C tree examined, n = 100,000, Apple M1. Lower is better.}
\begin{tabular}{>{\raggedright\arraybackslash}p{\dimexpr 0.1420\linewidth-2\tabcolsep\relax}>{\raggedleft\arraybackslash}p{\dimexpr 0.0682\linewidth-2\tabcolsep\relax}>{\raggedleft\arraybackslash}p{\dimexpr 0.1477\linewidth-2\tabcolsep\relax}>{\raggedleft\arraybackslash}p{\dimexpr 0.1648\linewidth-2\tabcolsep\relax}>{\raggedleft\arraybackslash}p{\dimexpr 0.1648\linewidth-2\tabcolsep\relax}>{\raggedleft\arraybackslash}p{\dimexpr 0.1477\linewidth-2\tabcolsep\relax}>{\raggedleft\arraybackslash}p{\dimexpr 0.1648\linewidth-2\tabcolsep\relax}}
\toprule
\textbf{Data} & \textbf{k} & \textbf{C k-d tree} & \textbf{sklearn KDTree} & \textbf{sklearn BallTree} & \textbf{Brute force} & \textbf{Examined (\%)} \\
\midrule
Uniform & 2 & 0.24 & 0.63 & 1.39 & 116 & <0.1 \\
 & 4 & 0.60 & 1.42 & 7.22 & 118 & <0.1 \\
 & 8 & 7.85 & 9.37 & 51.8 & 120 & 2.0 \\
 & 12 & 135 & 83.1 & 403 & 131 & 29.5 \\
 & 16 & 519 & 487 & 1,506 & 131 & 97.4 \\
 & 32 & 1,312 & 3,601 & 3,529 & 134 & 100 \\
 & 64 & 3,588 & 11,965 & 12,443 & 150 & 100 \\
Clustered & 2 & 0.24 & 0.64 & 5.09 & 115 & <0.1 \\
 & 4 & 0.64 & 1.45 & 18.6 & 117 & 0.1 \\
 & 8 & 5.20 & 7.39 & 40.2 & 120 & 1.4 \\
 & 12 & 18.4 & 31.8 & 82.3 & 123 & 4.1 \\
 & 16 & 28.4 & 61.7 & 152 & 125 & 5.1 \\
 & 32 & 83.5 & 171 & 424 & 132 & 6.5 \\
 & 64 & 687 & 503 & 1,366 & 152 & 20.4 \\
\bottomrule
\end{tabular}
\end{table}

Clustered data held up longer. Within a cluster the points still fill all k dimensions, but a query mostly competes with the roughly 5,000 points in its own cluster, so pruning keeps working. The tree examined 5.1\% of the points at k = 16 and 6.5\% at k = 32, and stayed ahead of brute force through k = 32 (4.4 and 1.6 times faster). At k = 48 it examined 11.7\% of the points, and brute force was 1.8 times faster.

Neither the C tree nor scikit-learn's KDTree was consistently faster than the other. The C tree was 1.2 to 2.7 times faster on uniform data up to k = 8 and 1.2 to 2.6 times faster on clustered data up to k = 48. scikit-learn's KDTree won on uniform data from k = 10 to 16 and on clustered data at k = 64. BallTree never beat the C tree. I would not read much into these gaps. scikit-learn's trees use larger leaves by default, support k-nearest queries and many distance metrics, and store extra bounds. The differences between implementations were factors of two or three, small next to the orders of magnitude that dimensionality added. Build times were small everywhere: 0.01 to 0.03 s for the C tree at n = 100,000 and 0.02 to 0.27 s for the scikit-learn trees.

\subsection{Testing the n ≫ 2ᵏ rule}

If the rule of thumb were exact, the break-even dimension would sit near k = log\textsubscript{2} n and move up by about 3.3 dimensions every time n grows tenfold. Figure 4 and Table 3 show what happened on uniform data. The left panel shows the share of points each query examined. The right panel shows the speedup over brute force, with dotted lines marking log\textsubscript{2} n.

\begin{figure}[htbp]
\centering
\includegraphics[width=1.00\linewidth]{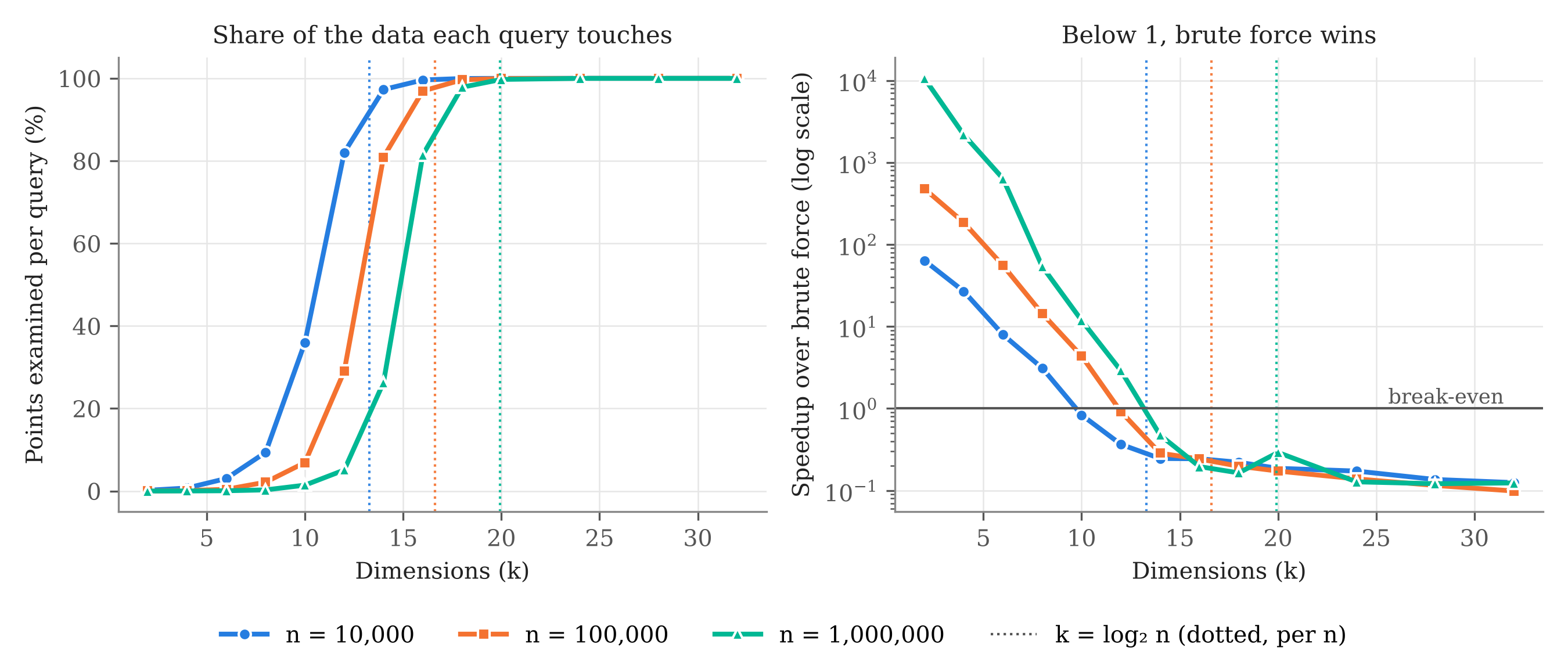}
\caption{Uniform data at three sizes, Apple M1. Left: share of points examined per query. Right: speedup of the C tree over brute force (log scale); the solid line marks break-even. Dotted vertical lines mark k = log₂ n for each n.}
\end{figure}

\begin{table}[htbp]
\centering
\footnotesize
\caption{Break-even dimension on uniform data (Apple M1), estimated by log-linear interpolation of the speedup between the two measured dimensions that bracket 1.0.}
\begin{tabular}{>{\raggedright\arraybackslash}p{\dimexpr 0.1442\linewidth-2\tabcolsep\relax}>{\raggedleft\arraybackslash}p{\dimexpr 0.0962\linewidth-2\tabcolsep\relax}>{\raggedleft\arraybackslash}p{\dimexpr 0.1442\linewidth-2\tabcolsep\relax}>{\raggedleft\arraybackslash}p{\dimexpr 0.1976\linewidth-2\tabcolsep\relax}>{\raggedleft\arraybackslash}p{\dimexpr 0.1976\linewidth-2\tabcolsep\relax}>{\raggedleft\arraybackslash}p{\dimexpr 0.2201\linewidth-2\tabcolsep\relax}}
\toprule
\textbf{n} & \textbf{log₂ n} & \textbf{Break-even k} & \textbf{Last win} & \textbf{First loss} & \textbf{Examined at bracket (\%)} \\
\midrule
10,000 & 13.3 & 9.7 & 3.11× at k = 8 & 0.83× at k = 10 & 9.4–36.0 \\
100,000 & 16.6 & 11.9 & 4.37× at k = 10 & 0.92× at k = 12 & 6.9–29.0 \\
1,000,000 & 19.9 & 13.2 & 2.89× at k = 12 & 0.47× at k = 14 & 5.1–26.3 \\
\bottomrule
\end{tabular}
\end{table}

The rule was optimistic at every size. The tree stopped paying off 3.6 dimensions before log\textsubscript{2} n at n = 10,000, 4.7 before it at n = 100,000 and 6.7 before it at n = 1,000,000. Growing the data a hundredfold bought fewer than four extra dimensions. The examined-share column explains why. At n = 10\textsuperscript{6} the tree lost at k = 14 while examining 26\% of the points, and at n = 10\textsuperscript{5} it lost at k = 12 while examining 29\%. Each of those distances costs far more than a distance inside a BLAS matrix multiplication: the tree computes them one at a time, jumps between leaves and, at larger n, works on data that no longer fits in cache. Avoiding most of the data is not enough. The tree has to avoid nearly all of it.

\subsection{Real data}

California Housing coordinates are the kind of data k-d trees were designed for. On the 2-D version the tree answered a query in 0.22 µs against 28 µs for brute force, 127 times faster (Table 4). With all eight features the tree was still 9.5 times faster and examined under 3\% of the points. That is far better than uniform data managed at k = 8, because real features are correlated and fill only a thin part of the 8-D space.

\begin{table}[htbp]
\centering
\scriptsize
\caption{California Housing, time per query (µs), Apple M1.}
\begin{tabular}{>{\raggedright\arraybackslash}p{\dimexpr 0.2511\linewidth-2\tabcolsep\relax}>{\raggedleft\arraybackslash}p{\dimexpr 0.0908\linewidth-2\tabcolsep\relax}>{\raggedleft\arraybackslash}p{\dimexpr 0.0427\linewidth-2\tabcolsep\relax}>{\raggedleft\arraybackslash}p{\dimexpr 0.1122\linewidth-2\tabcolsep\relax}>{\raggedleft\arraybackslash}p{\dimexpr 0.1229\linewidth-2\tabcolsep\relax}>{\raggedleft\arraybackslash}p{\dimexpr 0.1229\linewidth-2\tabcolsep\relax}>{\raggedleft\arraybackslash}p{\dimexpr 0.1175\linewidth-2\tabcolsep\relax}>{\raggedleft\arraybackslash}p{\dimexpr 0.1400\linewidth-2\tabcolsep\relax}}
\toprule
\textbf{Dataset} & \textbf{n} & \textbf{k} & \textbf{C k-d tree} & \textbf{sklearn KDTree} & \textbf{sklearn BallTree} & \textbf{Brute force} & \textbf{Examined (\%)} \\
\midrule
California Housing, coordinates & 19,433 & 2 & 0.22 & 0.69 & 4.48 & 28.5 & <0.1 \\
California Housing, 8 features & 19,433 & 8 & 2.91 & 3.48 & 35.0 & 27.7 & 2.7 \\
\bottomrule
\end{tabular}
\end{table}

Fashion-MNIST shows both ends (Figure 5, Table 5). On raw pixels the tree examined every image and took 40 ms per query, 63 times slower than brute force. After PCA the tree comes back into play, but only at low k. With 16 components it examined 8\% of the points and ran 3.0 times faster than brute force on the same reduced data, and 26 times faster than a brute-force scan of the raw pixels. With 32 components, brute force on the reduced data was 1.4 times faster than the tree. Reducing dimensions helped brute force as well: a scan over 32 components was 8.2 times faster than a scan over raw pixels.

\begin{figure}[htbp]
\centering
\includegraphics[width=0.70\linewidth]{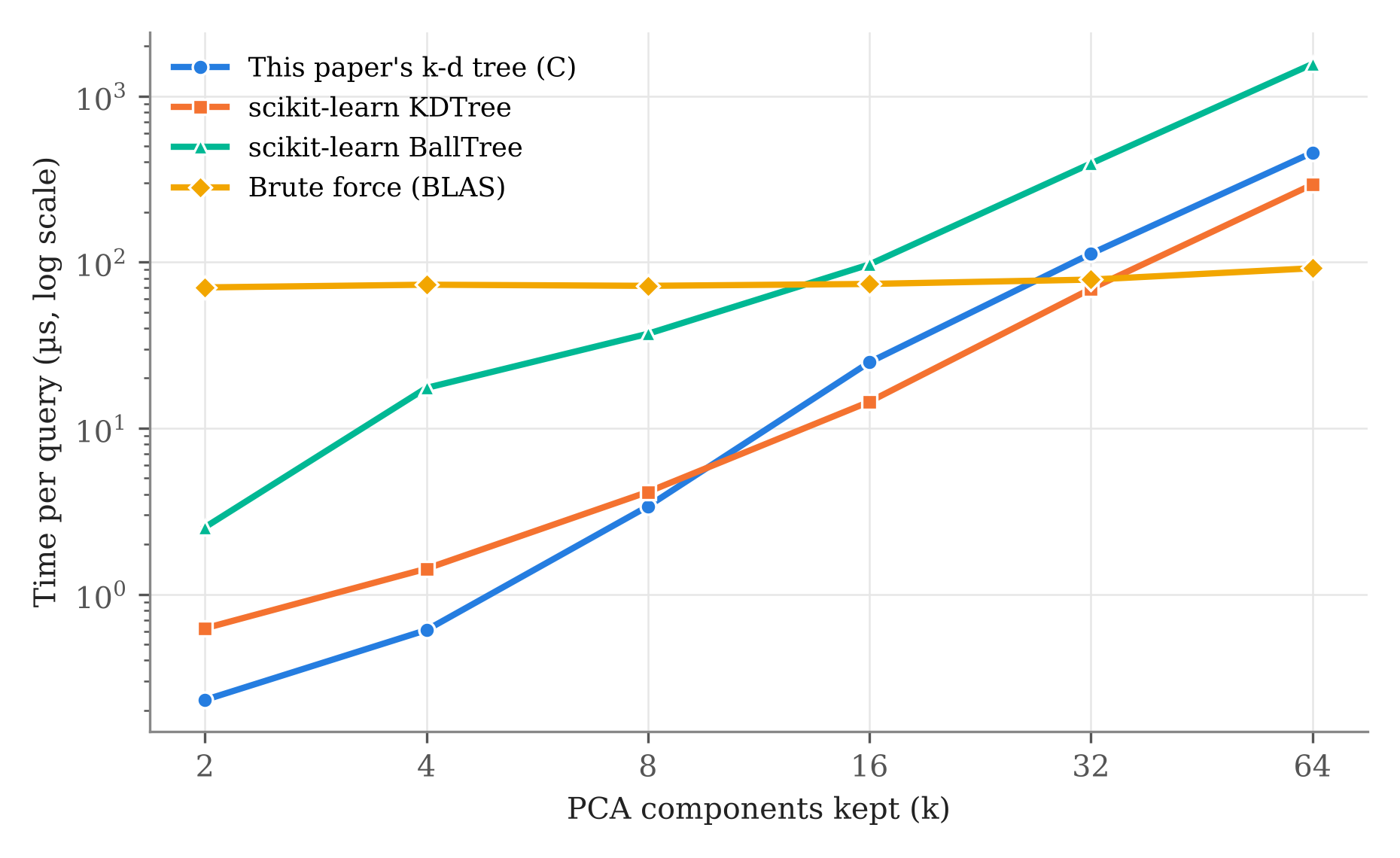}
\caption{Fashion-MNIST after PCA, Apple M1: time per query against the number of components kept (60,000 training images, 1,000 test queries).}
\end{figure}

Reducing dimensions changes the answer, though, and a speed number alone hides that. Searching exactly in the reduced space returned the same neighbor as the raw-pixel search for 23.5\% of queries at 16 components and 37\% at 32. For classification, what matters is whether that neighbor has the right label. Here the loss was moderate: 1-NN accuracy was 80.4\% with 16 components, 83.0\% with 32 and 84.4\% on raw pixels.

\begin{table}[htbp]
\centering
\scriptsize
\caption{Fashion-MNIST, Apple M1: what PCA costs in fidelity and buys in speed. "Same neighbor" is the share of queries whose 1-NN matches the raw-pixel 1-NN. The last column compares the C tree with brute force on raw pixels.}
\begin{tabular}{>{\raggedright\arraybackslash}p{\dimexpr 0.1068\linewidth-2\tabcolsep\relax}>{\raggedleft\arraybackslash}p{\dimexpr 0.1229\linewidth-2\tabcolsep\relax}>{\raggedleft\arraybackslash}p{\dimexpr 0.1229\linewidth-2\tabcolsep\relax}>{\raggedleft\arraybackslash}p{\dimexpr 0.1229\linewidth-2\tabcolsep\relax}>{\raggedleft\arraybackslash}p{\dimexpr 0.1122\linewidth-2\tabcolsep\relax}>{\raggedleft\arraybackslash}p{\dimexpr 0.1335\linewidth-2\tabcolsep\relax}>{\raggedleft\arraybackslash}p{\dimexpr 0.1175\linewidth-2\tabcolsep\relax}>{\raggedleft\arraybackslash}p{\dimexpr 0.1613\linewidth-2\tabcolsep\relax}}
\toprule
\textbf{k} & \textbf{Variance kept (\%)} & \textbf{Same neighbor (\%)} & \textbf{1-NN accuracy (\%)} & \textbf{C tree (µs)} & \textbf{Brute, same k (µs)} & \textbf{Examined (\%)} & \textbf{Speedup vs raw brute} \\
\midrule
2 & 46.8 & 0.3 & 44.6 & 0.23 & 70.4 & <0.1 & 2,775× \\
4 & 57.8 & 2.4 & 63.5 & 0.61 & 73.1 & 0.2 & 1,053× \\
8 & 69.3 & 9.6 & 75.0 & 3.38 & 72.0 & 1.4 & 189× \\
16 & 76.5 & 23.5 & 80.4 & 24.9 & 73.9 & 8.0 & 25.7× \\
32 & 82.6 & 37.1 & 83.0 & 112 & 78.4 & 16.5 & 5.7× \\
64 & 88.1 & 51.8 & 83.1 & 456 & 91.8 & 25.9 & 1.4× \\
784 (raw) & 100 & 100.0 & 84.4 & 40,434 & 641 & 100 & 0.02× \\
\bottomrule
\end{tabular}
\end{table}

\subsection{Ablations: split rule and bucket size}

The split rule hardly mattered on uniform or clustered data. Both rules examined almost the same share of points, and query times stayed within 10\% of each other (Table 6). On stretched data it mattered a lot. With the cyclic rule, the tree keeps spending levels on coordinates whose range is tiny, so its cells end up long and thin. At k = 16 the cyclic tree examined 9.3\% of the points per query against 0.2\% for the spread rule, and took 47.9 µs against 1.9 µs. Real features with very different scales, such as unstandardized income and room counts, behave like this case. The EPYC machine showed the same pattern: the spread rule was 28 times faster at k = 16 on stretched data and within 10\% of the cyclic rule on uniform and clustered data.

\begin{table}[htbp]
\centering
\footnotesize
\caption{Cyclic versus widest-spread split rule, n = 100,000, Apple M1.}
\begin{tabular}{>{\raggedright\arraybackslash}p{\dimexpr 0.1603\linewidth-2\tabcolsep\relax}>{\raggedleft\arraybackslash}p{\dimexpr 0.0534\linewidth-2\tabcolsep\relax}>{\raggedleft\arraybackslash}p{\dimexpr 0.1763\linewidth-2\tabcolsep\relax}>{\raggedleft\arraybackslash}p{\dimexpr 0.1763\linewidth-2\tabcolsep\relax}>{\raggedleft\arraybackslash}p{\dimexpr 0.1389\linewidth-2\tabcolsep\relax}>{\raggedleft\arraybackslash}p{\dimexpr 0.1389\linewidth-2\tabcolsep\relax}>{\raggedleft\arraybackslash}p{\dimexpr 0.1560\linewidth-2\tabcolsep\relax}}
\toprule
\textbf{Data} & \textbf{k} & \textbf{Examined, cyclic (\%)} & \textbf{Examined, spread (\%)} & \textbf{Cyclic (µs)} & \textbf{Spread (µs)} & \textbf{Speedup} \\
\midrule
Uniform & 4 & <0.1 & <0.1 & 0.56 & 0.56 & 1.0× \\
 & 8 & 2.0 & 2.0 & 8.23 & 8.51 & 1.0× \\
 & 16 & 97.6 & 97.6 & 527 & 563 & 0.9× \\
Anisotropic & 4 & 0.1 & <0.1 & 0.62 & 0.58 & 1.1× \\
 & 8 & 1.3 & 0.2 & 5.58 & 1.21 & 4.6× \\
 & 16 & 9.3 & 0.2 & 47.9 & 1.94 & 24.6× \\
Clustered & 4 & 0.1 & 0.1 & 0.67 & 0.65 & 1.0× \\
 & 8 & 1.5 & 1.4 & 5.51 & 5.76 & 1.0× \\
 & 16 & 5.1 & 4.9 & 29.3 & 28.4 & 1.0× \\
\bottomrule
\end{tabular}
\end{table}

Bucket size trades distance computations for tree overhead (Table 7). One point per leaf, the textbook layout, was the slowest setting: 25 µs per query at k = 8, against 8.3 µs with b = 16 and 7.8 µs with b = 32. At k = 3, b = 16 was the fastest. I fixed b = 16 from a preliminary sweep before the main runs. At k = 8, b = 32 would have made the tree about 1.1 times faster on both machines. Near break-even the speedup changes three- to sixfold every two dimensions, so that gain would likely move the break-even points by well under one dimension.

\begin{table}[htbp]
\centering
\small
\caption{Effect of bucket size b on query time (µs), uniform data, n = 100,000, Apple M1.}
\begin{tabular}{>{\raggedright\arraybackslash}p{\dimexpr 0.4000\linewidth-2\tabcolsep\relax}>{\raggedleft\arraybackslash}p{\dimexpr 0.3000\linewidth-2\tabcolsep\relax}>{\raggedleft\arraybackslash}p{\dimexpr 0.3000\linewidth-2\tabcolsep\relax}}
\toprule
\textbf{Bucket size b} & \textbf{k = 3} & \textbf{k = 8} \\
\midrule
1 & 0.68 & 24.9 \\
2 & 0.55 & 17.9 \\
4 & 0.43 & 13.8 \\
8 & 0.40 & 12.0 \\
16 & 0.34 & 8.29 \\
32 & 0.35 & 7.80 \\
64 & 0.36 & 8.02 \\
128 & 0.43 & 8.96 \\
\bottomrule
\end{tabular}
\end{table}

\subsection{A second machine}

Every experiment was repeated on the EPYC machine, and Table 8 lines up the main numbers. The hardware-independent results matched exactly. Every examined share, every same-neighbor rate and every 1-NN accuracy was identical on both machines, which confirms that the two runs did the same work. The EPYC machine ran the whole benchmark twice. The median difference between its two runs was 1\%, 12 of 252 measurements differed by more than 10\% (the largest by 44\%), and the break-even estimates came out identical in both runs.

Brute force ran 1.5 to 3.0 times faster on the M1, and the gap grew with k. The C tree was only 1.05 to 1.8 times faster there. If brute-force speed alone decided the outcome, the M1 should have broken even several dimensions earlier. It did not: the break-even points on the two machines were within one dimension of each other.

A better predictor is the cost of one tree distance, traversal included, measured in brute-force distances. I computed it from runs where the tree examined more than 20\% of the points, so that distance work dominates the query. The median was 6.3 on the M1 and 5.4 on the EPYC machine. If each tree distance costs c brute-force distances, the tree wins only when it examines fewer than about 1/c of the points: 16\% on the M1 and 19\% on the EPYC machine. The measured boundaries sit in that range. On the M1 every win examined at most 9.4\% of the points, and every run above 11.7\% lost. On the EPYC machine wins and losses overlapped between 20\% and 30\%, because the ratio varies from run to run (its interquartile range was 3.8 to 9.2). As a rule it is rough, but it explains why two very different machines landed so close together.

\begin{table}[htbp]
\centering
\small
\caption{The same experiments on two machines (EPYC: first of two runs). Examined shares, same-neighbor rates and accuracies were identical on both and are not repeated here.}
\begin{tabular}{>{\raggedright\arraybackslash}p{\dimexpr 0.5513\linewidth-2\tabcolsep\relax}>{\raggedleft\arraybackslash}p{\dimexpr 0.1923\linewidth-2\tabcolsep\relax}>{\raggedleft\arraybackslash}p{\dimexpr 0.2564\linewidth-2\tabcolsep\relax}}
\toprule
\textbf{Measure} & \textbf{Apple M1} & \textbf{AMD EPYC (GitHub Actions)} \\
\midrule
Brute force, synthetic sets (µs per query) & 115–152 & 178–448 \\
Break-even k, uniform, n = 10⁴ / 10⁵ / 10⁶ & 9.7 / 11.9 / 13.2 & 9.4 / 12.5 / 13.0 \\
Last k where the tree wins, clustered & 32 & 48 \\
Cost of one tree distance in brute-force distances & 6.3 & 5.4 \\
Largest examined share in any tree win (\%) & 9.4 & 29.5 \\
Smallest examined share in any tree loss (\%) & 11.7 & 20.4 \\
Housing coordinates: tree vs brute & 127× & 132× \\
Fashion PCA-16 tree vs raw-pixel brute & 25.7× & 60.4× \\
Fashion PCA-32 tree vs brute on PCA-32 & 0.70× & 1.42× \\
Fashion raw pixels: tree slower than brute by & 63.1× & 19.9× \\
\bottomrule
\end{tabular}
\end{table}

\section{Discussion}

Four practical points come out of these numbers.

\textbf{Measure the examined share before trusting the tree.} Counting distances per query on a few hundred sample queries takes seconds. On both machines one tree distance cost five to six and a half brute-force distances, so the tree had to skip roughly 80 to 85\% of the data just to break even, and in practice the safe line was lower: on the M1 the tree never won above 9.4\%. A tree that vectorized its distance computations would lower that cost and widen the margin.

\textbf{Treat n ≫ 2ᵏ as an upper bound.} On both machines the real break-even for uniform data came 3.6 to 6.9 dimensions before log\textsubscript{2} n and moved slowly with n. For data that looks uniform, I would expect a k-d tree to pay off up to about 9 dimensions and to need a test beyond that.

\textbf{Count the data's real dimensions, not its columns.} Clustered data kept the tree ahead up to 32 dimensions on the M1 and 48 on the EPYC machine, and eight correlated housing features behaved like an easy low-dimensional problem. When the data has too many dimensions, reducing it first helps, but check which search to pair it with. On Fashion-MNIST a k-d tree was the best choice at 16 PCA components on both machines. At 32 components the C tree beat a scan of the reduced data on the EPYC machine but not on the M1. Accuracy has a price too: 16 components cost 4 points of 1-NN accuracy.

\textbf{Use the widest-spread rule when features have different scales.} It costs one extra pass over the points at each node during the build and changed query time by less than 10\% on well-scaled data on both machines. On stretched data it was the difference between examining 9.3\% and 0.2\% of the points.

\section{Threats to Validity}

The two machines differ in CPU, BLAS library and compiler, so this study can show how much the outcome moves between machines but not which of those differences moves it most. The EPYC machine is a shared cloud server, and a few of its measurements varied by up to 44\% between runs, although the break-even estimates did not change. Everything ran single-threaded with the best of three runs. Multi-threading would help both brute force and tree queries, and I did not measure how it shifts break-even. The synthetic distributions are simple, and real data will fall somewhere between the uniform and clustered cases. Only exact 1-NN queries were tested; k-NN and range queries prune less aggressively and would likely break even earlier. The scikit-learn trees ran with default settings, not tuned ones, and the C tree used b = 16 although both machines slightly preferred b = 32 at k = 8. PCA fitting time is not included in the Fashion-MNIST query times. Finally, the brute-force baseline uses the fast expansion formula, which is the common choice in practice but loses some precision near ties.

\section{Conclusion}

The k-d tree is still an excellent structure for low-dimensional data. On real geographic coordinates it answered queries about 130 times faster than a scan on both machines, and eight correlated features gave it an easy job. Its limit arrives sooner than the folk rule suggests, though. On uniform data it lost to a BLAS scan at about 9 to 13 dimensions, depending on n, well before log\textsubscript{2} n, and more data barely moved that limit. Running the same code on two machines showed why the limit is so stable. One tree distance cost five to six and a half brute-force distances on both, so on either machine the tree had to skip most of the data to win. For high-dimensional data, reducing dimensions first is the practical path, with a check on both the accuracy cost and whether a plain scan of the reduced data is already enough. Natural next steps are multi-threaded and k-NN versions of these measurements, and a tree that vectorizes distance computation inside leaves, which would lower that cost ratio and push the break-even point outward.

\section*{Code and Data Availability}
\addcontentsline{toc}{section}{Code and Data Availability}

The C implementation, benchmark scripts, figure code, raw CSV results from both machines (results/ for the M1, results\_epyc/ and results\_epyc\_run2/ for the two EPYC runs) and the GitHub Actions workflow that produced the EPYC results are available at \url{https://github.com/limon-nawaj/kdtree-dimensions}. Fashion-MNIST is available from \url{https://github.com/zalandoresearch/fashion-mnist}, and the California Housing CSV used here is distributed with Geron's handson-ml2 repository (\url{https://github.com/ageron/handson-ml2}).

\section*{Use of AI Tools}
\addcontentsline{toc}{section}{Use of AI Tools}

This paper builds on a paper on k-d trees that I wrote for Algorithms and Data Structures during my MS studies at Illinois State University. That paper provided the topic and the basis for the background material in Section 2. I extended it into an empirical study with the help of Claude (Anthropic), which I used as a coding and writing assistant, including help with experiment design, code, analysis, figures, and editing. I ran all experiments on my own laptop and through GitHub Actions on my repository, tested the setup and found and corrected a thread-pinning problem in the laptop runs, and reviewed all code, results, and text. I take full responsibility for the content of this paper.

\bibliographystyle{plainnat}
\bibliography{references}
\end{document}